\documentclass[aps,prl,reprint,superscriptaddress]{revtex4-2}
\usepackage{graphicx}       
\usepackage{hyperref}
\usepackage[normalem]{ulem}
\usepackage{amsmath}
\usepackage[usenames,dvipsnames]{xcolor}
\definecolor{cream}{RGB}{222,217,201}

\begin{document}

\title{Pressure-Tuned Magnetic Phonons via Crystal-Field Coupling in a Spin-Orbit-Entangled Magnet}

\author{Ghulam Hussain$^\dag$}
\affiliation{Division of Natural and Applied Sciences, Duke Kunshan University, Kunshan, Jiangsu 215316, China}
\author{Jianbo Zhang$^\dag$}
\affiliation{Center for High-Pressure Science and Technology Advanced Research, Beijing 100094, China}
\author{B. Shanta}
\affiliation{Division of Natural and Applied Sciences, Duke Kunshan University, Kunshan, Jiangsu 215316, China}
\author{Caoshun Zhang}
\affiliation{Center for High-Pressure Science and Technology Advanced Research, Beijing 100094, China}
\author{Dong Wang}
\affiliation{Center for High-Pressure Science and Technology Advanced Research, Beijing 100094, China}
\author{Weicheng Guo}
\affiliation{Center for High-Pressure Science and Technology Advanced Research, Beijing 100094, China}
\author{Man Zhang}
\affiliation{Division of Natural and Applied Sciences, Duke Kunshan University, Kunshan, Jiangsu 215316, China}
\affiliation{Department of Electronic and Information
Engineering, School of Engineering, Westlake University, Hangzhou, Zhejiang 310030, China}
\author{Zechang Xiong}
\affiliation{Division of Natural and Applied Sciences, Duke Kunshan University, Kunshan, Jiangsu 215316, China}
\author{Robert Oliva}
\affiliation{Geosciences Barcelona (geo3bcn-CSIC), C/Lluís Solé i Sabarís s/n, 08028 Barcelona,
Catalonia, Spain}
\author{Yang Ding}
\affiliation{Center for High-Pressure Science and Technology Advanced Research, Beijing 100094, China}
\author{Xiawa Wang}
\thanks{Corresponding authors: \\xiawa.wang@dukekunshan.edu.cn}
\affiliation{Division of Natural and Applied Sciences, Duke Kunshan University, Kunshan, Jiangsu 215316, China}

\date{\today}
\begin{abstract}

The coupling between magnetic electronic excitations and lattice vibrations can give rise to magnetic-field-sensitive phonon dynamics, yet how their energetic alignment governs this response remains poorly understood. Here, we investigate this interplay in the spin-orbit-entangled triangular-lattice magnet $\mathrm{Na_2BaCo(PO_4)_2}$ using high-pressure Raman spectroscopy, synchrotron x-ray diffraction, and first-principles calculations. By tuning the crystal-field (CEF) excitations relative to phonon energies, we reveal distinct manifestations of CEF-mediated magnetic phonon responses. In the off-resonant regime, virtual CEF transitions modify the phonon self-energy, producing magnetic-field-induced splitting of a low-frequency $E_g$ mode. As pressure brings a CEF excitation toward resonance with another $E_g$ phonon, the interaction evolves into pronounced vibronic hybridization, manifested by a three-branch spectrum and substantial redistribution of CEF character. A higher-energy CEF--phonon channel further exhibits pressure-dependent suppression of field-induced Raman spectral-weight transfer as the energetic detuning increases. These results establish energetic alignment and orbit--lattice coupling as key determinants of magnetic-field-sensitive lattice dynamics, connecting virtual CEF dressing to resonant vibronic hybridization.

\end{abstract}
\maketitle

Lattice vibrations are commonly described as nonmagnetic excitations governed by the interatomic force constants of a crystal. In magnetic materials, however, coupling to electronic degrees of freedom can make phonon spectra sensitive to magnetic fields, as demonstrated by field-induced splitting of degenerate phonons in rare-earth compounds such as CeF$_3$ and PrF$_3$ \cite{schaack1975magnetic,dahl1986davydov}. More recently, pronounced magnetic-field-dependent phonon responses and large effective phonon magnetic moments have been demonstrated in the spin–orbit-coupled magnet CoTiO$_3$, where coupling to spin–orbit excitons provides a microscopic route to transferring magnetic character to lattice vibrations \cite{lujan2024spin,mai2025spin}. Complementary theoretical studies have shown that orbit–lattice coupling can generate large effective phonon magnetic moments through hybridization with orbital electronic excitations \cite{chaudhary2024giant}. These effects can be particularly rich in spin–orbit-entangled systems, where crystal-field (CEF) states retain substantial orbital character and lattice distortions modify the local electronic environment. Related magnetoelastic effects and CEF–phonon interactions have been reported in several magnetic compounds \cite{brinzari2013electron,boldyrev2014coupling,lee2008raman,zhai2011high,vcermak2019magnetoelastic}. Nevertheless, how CEF-mediated interactions generate magnetic phonon responses, and how the interplay between coupling strength and energetic alignment governs the evolution from virtual CEF dressing to resonant CEF–phonon hybridization, remain incompletely understood. 

Na$_2$BaCo(PO$_4$)$_2$ (NBCPO) is a spin–orbit-entangled triangular-lattice antiferromagnet in which Co$^{2+}$ ions form well-separated triangular layers. The local electronic states of Co$^{2+}$ are shaped by the combined effects of spin--orbit coupling and the crystal field, giving rise to low-lying CEF excitations that can interact with lattice vibrations. Previous studies have established its frustrated magnetic behavior and field-induced quantum phases \cite{zhong2019strong,lee2021temporal,sheng2022two,peri2024probing,xiang2024giant,shu2026giant,cui2026spin,gao2022spin,ferreira2026direct,woodland2025continuum}, while Raman spectroscopy has identified its CEF excitations, Zeeman splitting, and CEF–phonon coupling \cite{hussain2025experimental}. Hydrostatic pressure offers a complementary means of tuning the interplay between electronic and lattice degrees of freedom. Studies of related cobaltates have shown that compression can modify CoO$_6$ distortions and magnetic energy scales \cite{huyan2022hydrostatic,poldi2025pressure}. In NBCPO, pressure provides an opportunity to investigate how changes in CEF–phonon energetic alignment and the local lattice environment govern the transfer of magnetic-field sensitivity to lattice excitations.

In this work, we combine high-pressure synchrotron x-ray diffraction, pressure- and magnetic-field-dependent Raman spectroscopy, and first-principles and point-charge calculations to investigate CEF--phonon interactions in NBCPO. We demonstrate that the energetic detuning between CEF excitations and phonons governs the nature of their magnetic-field-dependent response. In the off-resonant regime, virtual CEF transitions induce phonon splitting through a field-dependent phonon self-energy, whereas near resonance, the interaction evolves into pronounced vibronic hybridization, producing a three-branch spectrum and redistribution of CEF character. A higher-energy CEF--phonon channel further exhibits pressure-dependent suppression of field-induced Raman spectral-weight transfer as the modes become increasingly detuned. Together, these results establish energetic alignment and orbit--lattice coupling as key determinants of magnetic-field-sensitive lattice dynamics.

\begin{figure*}[htbp]
\centering
\includegraphics[width=\textwidth]{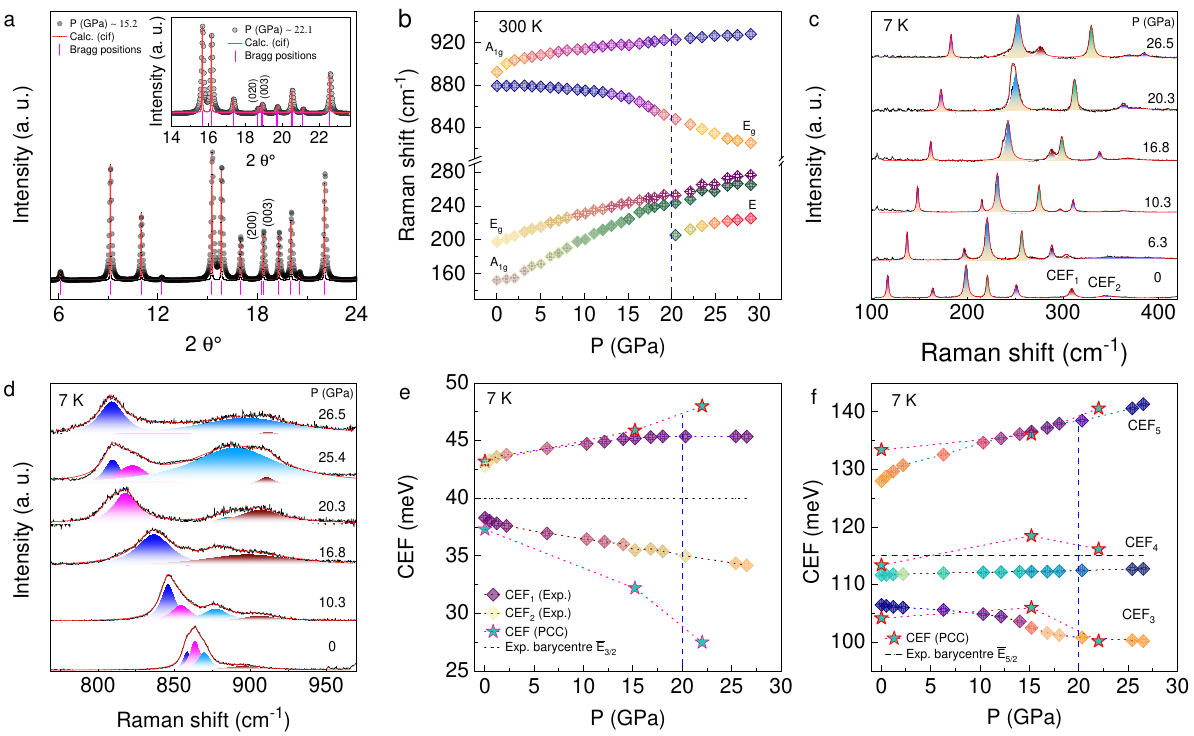}
\caption{High-pressure structural and spectroscopic evolution of $\mathrm{Na_2BaCo(PO_4)_2}$. (a) Synchrotron XRD pattern at 15.2~GPa. Black circles, red line, and magenta ticks denote the measured intensity, calculated profile, and Bragg positions, respectively. Inset: pattern at 22.1~GPa. (b) Pressure dependence of selected Raman-active modes at 300~K. (c) Raman spectra at 7~K across the structural transition. (d) Enlarged high-energy Raman spectra with multi-peak fits. (e, f) Pressure evolution of the CEF excitations at 7~K: CEF1--CEF2 in (e) and CEF3--CEF5 in (f). Square and star symbols denote experimental peak energies and point-charge computation results, respectively. Horizontal dashed lines mark the experimental barycenters $\overline{E}_{3/2}$ and $\overline{E}_{5/2}$, while vertical dashed lines mark the structural transition near 20~GPa.}
\label{fig}
\end{figure*}

NBCPO crystallizes in the trigonal $P\overline{3}m1$ structure at ambient pressure \cite{zhong2019strong}, with its CEF excitations and field-dependent spectroscopic response established previously \cite{hussain2025experimental}. Under compression, the $P\overline{3}m1$ phase persists to 20.3~GPa and transforms to the lower-symmetry $P321$ phase by 22.1~GPa [Fig.~1(a) and inset], marked by an additional diffraction reflection while sharp Bragg peaks persist; further structural details are given in Supplemental Material, Sec.~S1, and Fig.~S1(a--d). 

Room-temperature Raman spectra [Fig.~S1(e) and Fig.~S2(a--c)] reveal distinct pressure-dependent responses of the lattice modes. Figure~1(b) tracks representative modes near 152, 198, 879, and 892~cm$^{-1}$, together with a new Raman peak near 205~cm$^{-1}$ that emerges above the structural transition. Most modes exhibit pressure coefficients of $\sim$1.5--4.8~cm$^{-1}$GPa$^{-1}$, consistent with first-principles calculations and compression-induced lattice stiffening \cite{yan2023anisotropic,hinton2020response}. In contrast, the high-frequency internal modes of the PO$_4$ units exhibit opposite pressure trends: the $A_{1g}$ mode hardens, whereas the $E_g$ mode softens, consistent with observations in related compounds \cite{zhang2022doping}. Across the structural transition, their pressure coefficients change from $+1.51$ to $+0.61$ and from $-1.55$ to -2.62~cm$^{-1}$GPa$^{-1}$, respectively, indicating anisotropic changes in the internal PO$_4$ force constants rather than uniform stiffening of the phosphate units \cite{varma2019high,turnbull2024high}. 

At 7~K, the Raman spectra exhibit five CEF excitations near 309, 346, 862, 900, and 1036~cm$^-1$ [Figs.~1(c,d) and Supplemental [Fig.~S3--S4], forming two energy manifolds. These are assigned to transitions from the $j_{\mathrm{eff}}=1/2$ ground doublet to the $j_{\mathrm{eff}}=3/2$ and $j_{\mathrm{eff}}=5/2$ excited manifolds, respectively \cite{hussain2025experimental}. Point-charge calculations using the experimental crystal structures reproduce the overall energy scale and pressure evolution of the CEF excitations (Supplementary Tables S2) \cite{scheie2021pycrystalfield}. Under pressure, both CEF manifolds exhibit pronounced fan-out rather than uniform energy shifts [Fig.~1(e, f)]. In the lower-energy $j_{\mathrm{eff}}\approx3/2$ manifold, CEF$_1$ softens while CEF$_2$ hardens, increasing their separation from approximately 4--5~meV at ambient pressure to 11~meV at 22~GPa, while their mean energy remains near 40~meV. The higher-energy $j_{\mathrm{eff}}\approx5/2$ manifold exhibits similar broadening, with its energy width increasing from approximately 21--22 to 41~meV, despite only a modest shift in its mean energy from 116 to 118~meV. The fan-out of the two CEF manifolds, together with their nearly unchanged mean energies, indicates that compression primarily reshapes the anisotropic local crystal-field splitting rather than uniformly shifting the Co$^{2+}$ excitation energies. Notably, the CEF levels evolve largely continuously across the $P\overline{3}m1\rightarrow P321$ structural transition near 20~GPa, without an abrupt reconstruction of either manifold. Together with the pressure evolution of the phonon modes, this redistribution of CEF levels tunes the energetic alignment between electronic and vibrational excitations, thereby modifying the character of their interaction and the resulting magnetic-field-dependent lattice response \cite{brinzari2013electron,boldyrev2014coupling,lee2008raman,zhai2011high}.

\begin{figure*}[htbp]
    \centering
    \includegraphics[width=1\textwidth]{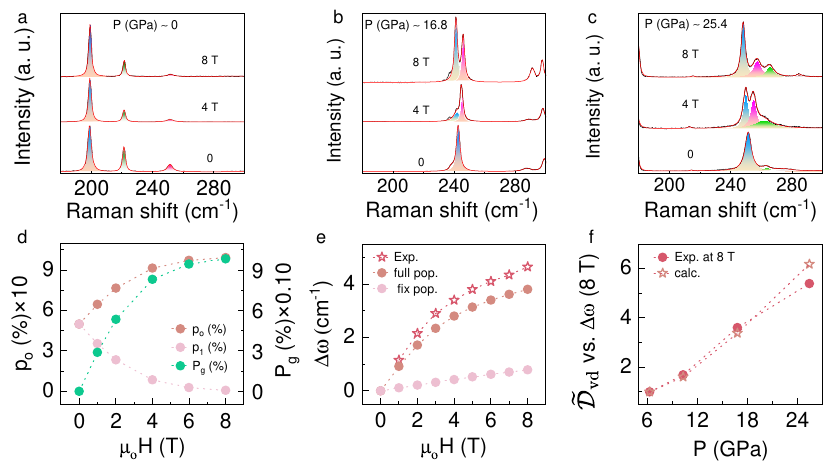}
    \caption{Magnetic-field-dependent Raman spectra at selected pressures. (a--c) Field-dependent Raman spectra measured at 0, 16.8, and 25.4~GPa.
(d) Magnetic-field dependence of the ground-doublet polarization, $P_g$, illustrating its progressive saturation with increasing field. (e) Experimental and calculated phonon splitting, $\Delta\omega$, with field-dependent and fixed zero-field CEF populations (16.8 GPa). (f) Pressure dependence of the normalized virtual-dressing descriptor, $\widetilde{\mathcal{D}}_{\mathrm{vd}}$, and the normalized experimental phonon splitting at 8~T, $\Delta\omega_{\mathrm{ph}}(8~\mathrm{T})$. Both quantities are normalized to their respective values at 6.3~GPa.}
\end{figure*}

Microscopically, a phonon can acquire magnetic-field sensitivity when lattice displacements modulate the local crystal-field environment, coupling lattice vibrations to magnetic electronic excitations. Through magnetoelastic (orbit--lattice) interactions, phonon states mix with magnetic CEF excitations, allowing phonon-dominated vibronic states to inherit magnetic-field sensitivity \cite{thalmeier1977optical, chaudhary2024giant}. Importantly, this response does not require the phonon and CEF excitation to be resonant. In the off-resonant regime, virtual admixture of Zeeman-active CEF states generates a field-dependent phonon self-energy, which can lift the degeneracy of doubly degenerate phonon modes and produce field-induced splitting \cite{juraschek2022giant}. We investigate this mechanism using a low-frequency $E_g$ phonon located near 200~cm$^{-1}$ at ambient pressure. Representative field-dependent Raman spectra at 0, 16.8, and 25.4~GPa are shown in Fig.~2(a--c), with additional spectra provided in Supplemental Fig.~S5(a--c).

The field-sensitive mode is an oxygen-dominated $E_g$ phonon involving displacements within the CoO$_6$/PO$_4$ framework. At ambient pressure, it lies near 200~cm$^{-1}$, well below CEF$_1$ and CEF$_2$ at approximately 309 and 346~cm$^{-1}$, respectively. Upon compression, the phonon hardens to approximately 242~cm$^{-1}$ at 16.8~GPa, approaching but remaining off-resonant with CEF$_1$ by approximately 45~cm$^{-1}$. Consistent with this energetic proximity, a field-induced splitting first becomes resolvable at 6.3~GPa and progressively strengthens, producing a well-resolved doublet at 16.8~GPa. Across the structural transition, the phonon eigenvector is reconstructed, with additional Co/Ba contributions and modified P--O displacements, while the field-induced splitting remains clearly observable in the high-pressure phase.

To identify the microscopic origin of the field-induced splitting, we describe the orbit--lattice interaction between the $E_g$ phonon and the Co$^{2+}$ CEF manifold by
\begin{equation}
\hat{H}_{\mathrm{OL}}=\sum_{\alpha}Q_{\alpha}\hat{G}_{\alpha},
\qquad
\hat{G}_{\alpha}=
\frac{\partial\hat{H}_{\mathrm{CEF}}}{\partial Q_{\alpha}},
\end{equation}
where $Q_{\alpha}$ denotes the displacement coordinate of the two phonon components, and $\hat{G}_{\alpha}$ describes the modulation of the local crystal field by lattice distortions. The coupling matrices are evaluated using frozen-phonon calculations along the DFT eigenvectors, as detailed in Supplemental Sec.~S3-1 \cite{curtis2023dynamics}. Although the excited CEF levels are negligibly populated at 7~K, they contribute to the phonon response through virtual transitions from the thermally occupied ground doublet. The resulting field-dependent CEF transitions generate a frequency-dependent $2\times2$ self-energy in the $E_g$ phonon subspace, whose anisotropic component lifts the degeneracy of the two phonon components (Supplemental Sec.~S3-3). Microscopically, Zeeman splitting of the ground-state Kramers doublet induces a population imbalance, modifying the relative contributions of virtual CEF transitions through orbit--lattice coupling. The resulting response reflects the interplay between electronic population redistribution, CEF excitation energies, and coupling matrix elements. Our calculations identify population redistribution as the primary source of the field-induced phonon anisotropy at 16.8~GPa, while the coupling strengths and CEF--phonon detunings govern the magnitude of the response.

To isolate the contribution of thermal population redistribution, we compare calculations using field-dependent Boltzmann occupations (full population) with those in which the occupations are fixed at their zero-field values (fixed population), while retaining the field dependence of the CEF energies and eigenstates in both cases (Supplemental Sec.~S3.3). The population redistribution within the ground CEF doublet can be characterized by its normalized polarization, $P_g=(p_0-p_1)/(p_0+p_1)$, where $p_0$ and $p_1$ are the thermal populations of the lower- and upper-energy states of the Zeeman-split doublet, respectively. As the Zeeman splitting increases relative to the thermal energy $k_BT$, $P_g$ approaches unity, indicating near-complete population of the lower-energy state [Fig.~2(d)]. Consistently, the full-population calculation captures the qualitative field dependence of the phonon splitting at 16.8~GPa, reproducing its initial growth and progressive saturation, whereas the fixed-population response remains strongly suppressed [Fig.~2(e)]. This contrast identifies electronic population redistribution as the primary origin of the field-induced response and its characteristic field dependence. The quantitative magnitude of the splitting, however, is also influenced by the pressure-dependent CEF--phonon interaction.

As shown in Supplemental Fig.~S5(e-f), the CEF$_0$--CEF$_1$ orbit--lattice coupling strength, $\mathcal{G}_{01}$, increases sharply upon initial compression, remains nearly constant up to 16.8~GPa, and subsequently decreases by approximately 34\% across the structural transition (from 74.02 to 48.64~meV/\AA\ at 25.4~GPa), coinciding with the reconstruction of the phonon eigenvector. In contrast, the CEF--phonon detuning, $\delta_{\mathrm{exp}}$, decreases continuously with increasing pressure. To quantify their combined effect, we convert the displacement-normalized coupling $\mathcal{G}_{01}$ into its zero-point scaled counterpart, $g_{01}^{\mathrm{zp}}$, by accounting for the phonon zero-point displacement amplitude. The resulting dimensionless descriptor, $\widetilde{\mathcal{D}}_{\mathrm{vd}}(P)$, is proportional to the squared ratio $g_{01}^{\mathrm{zp}}$ to the experimentally determined detuning $\delta_{\mathrm{exp}}$. It is normalized to unity at 6.3~GPa, with its full definition provided in Supplemental Sec.~S3.2. Figure~2(d) compares the calculated descriptor with the experimentally extracted phonon splitting at 8~T, $\Delta\omega_{\mathrm{ph}}(8~\mathrm{T},P)$, with both quantities normalized to their respective values at 6.3~GPa. Their similar pressure evolution indicates that the coupling--detuning interplay captures the dominant pressure dependence of the field-induced phonon response. Notably, although the orbit--lattice coupling weakens across the structural transition, the continued reduction in CEF--phonon detuning compensates for this decrease, sustaining the enhancement of the virtual CEF contribution. Consistent with this behavior, the measured 8-T splitting increases from 1.52~cm$^{-1}$ at 6.3~GPa to 4.65~cm$^{-1}$ at 16.8~GPa and further to 8.20~cm$^{-1}$ at 25.4~GPa.

The preceding results establish the role of virtual CEF transitions in generating a magnetic-field-dependent phonon self-energy in the off-resonant regime. When the CEF excitation approaches the phonon energy, however, the interaction can no longer be described solely in terms of virtual dressing. Instead, the system enters a near-resonant regime characterized by pronounced CEF--phonon hybridization and a redistribution of magnetic character between the coupled excitations. The near-resonant response is manifested in two distinct spectral channels: a field-tuned CEF$_1$--$E_g$ resonance near $300~\mathrm{cm^{-1}}$ and a pressure-dependent CEF$_3$--$E_g$ interaction in the higher-frequency region. We first examine the lower-energy resonance, whose magnetic-field-dependent peak positions evolve with pressure as summarized in Supplementary Fig.~S6(a-f). At ambient pressure, CEF$_1$ exhibits the conventional field-induced Zeeman splitting reported previously \cite{hussain2025experimental}. Upon compression, the resolved two-branch Zeeman structure is progressively suppressed: the dominant CEF$_1$ feature retains a clear positive field response, while the lower-energy partner is no longer resolved. Such asymmetric spectral weight is consistent with Zeeman-split CEF transitions, for which the Raman intensities are governed by the field-dependent populations and transition matrix elements of the underlying Kramers states, as observed in previous studies of crystal-field excitations \cite{dufour1995raman,ruf1992raman}.

\begin{figure}[!htbp]
       \centering
       \includegraphics[width=0.47\textwidth]{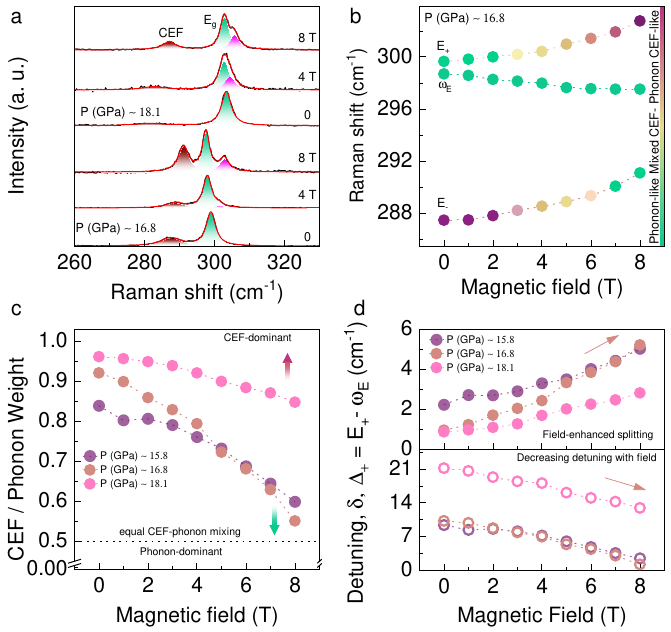}
       \caption{Magnetic-field-induced CEF--phonon hybridization near $300~\mathrm{cm^{-1}}$. (a) Field-dependent Raman spectra at 16.8 and 18.1~GPa. (b) Experimentally extracted Raman peak positions (symbols) at 16.8~GPa overlaid with the eigenenergies of the three-state vibronic model (dotted curves). The color scale indicates the CEF--phonon character of each branch, from phonon-like to CEF-like. (c) CEF weight of the lower hybrid branch, $W_{\mathrm{CEF}}^-$, at 15.8, 16.8, and 18.1~GPa. The dashed line at 0.5 marks equal CEF--phonon admixture. (d) Field evolution of the upper branch displacement $\Delta_+=E_+-\hbar\omega_E$ (upper panel) and CEF$_1$--phonon detuning $\delta$ (lower panel) at the three selected pressures.}
\end{figure} 

The $E_g$ phonon involved in this resonance near $300~\mathrm{cm^{-1}}$ is characterized by predominantly in-plane, antiparallel displacements of the two Na sublattices, accompanied by appreciable motions of the P--O framework, while Ba and Co remain essentially
stationary. As the magnetic field tunes their relative detuning, an additional Raman-active branch emerges at intermediate fields ($\sim$5~T), yielding a characteristic three-branch spectrum at 15.8, 16.8, and 18.1~GPa. Notably, the three spectral features shift collectively toward higher energies with increasing magnetic field, rather than exhibiting the characteristic splitting of an isolated Zeeman-active CEF excitation, supporting their interpretation as field-tuned CEF–phonon hybridized branches. Figure~3(a) shows the Raman spectra at 16.8 and 18.1~GPa measured under magnetic fields of 0, 4, and 8~T. The complete field-dependent spectra over the 0--8~T range at 15.8, 16.8, and 18.1~GPa are provided in Fig.~S6(c-e). To describe this response, we consider a minimal three-state vibronic model comprising the Zeeman-active CEF$_1$ excitation and the two components of the doubly degenerate $E_g$ phonon \cite{moseley2020inter}. In this basis, the effective Hamiltonian is expressed as
\begin{equation}
H_{\mathrm{eff}}(B)=
\begin{pmatrix}
E_{\mathrm{CEF}_1}(B) & V_1 & V_2 \\
V_1^* & \hbar\omega_E & 0 \\
V_2^* & 0 & \hbar\omega_E
\end{pmatrix},
\label{eq:three_level_vibronic}
\end{equation}
where $E_{\mathrm{CEF}_1}(B)$ is the field-dependent CEF excitation energy, $\omega_E$ is the bare angular frequency of the $E_g$ phonon, and $V_1$ and $V_2$ denote the coupling matrix elements between the CEF excitation and the two phonon components, respectively. Because the two phonon components are degenerate, they can be  transformed into a linear combination that couples to CEF$_1$ and an orthogonal combination that remains uncoupled. The resulting spectrum consists of two hybridized branches, together with an uncoupled phonon branch at $\hbar\omega_E$
\begin{equation}
\begin{aligned}
E_{\pm}(B)
&=\frac{E_{\mathrm{CEF}_1}(B)+\hbar\omega_E}{2}\\
&\quad\pm\sqrt{
\left[
\frac{E_{\mathrm{CEF}_1}(B)-\hbar\omega_E}{2}
\right]^2
+V_{\mathrm{eff}}^2},
\end{aligned}
\label{eq:hybridized_branches}
\end{equation}
, where $V_{\mathrm{eff}}=\sqrt{|V_1|^2+|V_2|^2}$ is the effective coupling strength \cite{sethi2019emergent}. Near resonance, level repulsion produces two field-dependent hybrid branches, $E_-$ and $E_+$, while the orthogonal phonon combination remains near $\hbar\omega_E$, reproducing the observed three-branch spectrum around $300~\mathrm{cm^{-1}}$.

Figure~3(b) shows the experimentally extracted Raman peak positions (symbols) at 16.8~GPa, overlaid with the eigenenergies of the three-state vibronic model (dotted curves). The color scale represents the CEF--phonon character of each branch, as determined from the model. As the magnetic field shifts the bare CEF$_1$ excitation toward $\omega_E$, the two hybrid branches progressively redistribute their CEF characters. Within the model, the CEF weight of the upper branch increases from approximately 0.08 at 0~T to 0.45 at 8~T, while that of the lower branch decreases from approximately 0.92 to 0.55. The branches thus approach nearly equal CEF admixture at 8~T. As an additional consistency check, the bare CEF$_1$ dispersion reconstructed from the experimentally extracted hybridized branches closely follows the independently calculated CEF$_1$ Zeeman response, with an RMS deviation of approximately $0.6~\mathrm{cm}^{-1}$ over the 0--8~T field range[Supplementary Fig.~S6(g)].

Extending the analysis to 15.8, 16.8, and 18.1~GPa reveals a pronounced pressure dependence of the field-induced CEF--phonon hybridization [Fig.~3(c)]. At all three pressures, the calculated CEF weight of the lower hybrid branch, $W_{\mathrm{CEF}}^-$, decreases with increasing magnetic field, indicating a corresponding transfer of CEF character to the upper branch. This redistribution is strongest at 16.8~GPa, where $W_{\mathrm{CEF}}^-$ decreases from 0.92 at 0~T to 0.55 at 8~T, approaching equal CEF--phonon admixture. In contrast, the reduction is more moderate at 15.8~GPa (0.84 to 0.60) and substantially suppressed at 18.1~GPa (0.96 to 0.85). To elucidate the origin of this pressure-dependent hybridization, Fig.~3(d) compares the field evolution of the CEF--phonon detuning $\delta$ (lower panel) with the upper-branch displacement $\Delta_+=E_+-\omega_E$ (upper panel). The detuning decreases with increasing magnetic field, indicating that the bare CEF excitation approaches the phonon energy, while the growing $\Delta_+$ reflects the accompanying enhancement of level repulsion. At 16.8~GPa, $\delta$ decreases to approximately $1.2~\mathrm{cm}^{-1}$ at 8~T, accompanied by an upper-branch displacement of $\Delta_+\simeq5.2~\mathrm{cm}^{-1}$. In contrast, at 18.1~GPa, the detuning remains approximately $13~\mathrm{cm}^{-1}$ at 8~T, with a smaller displacement of $\Delta_+\simeq2.8~\mathrm{cm}^{-1}$. These results demonstrate that pressure and magnetic field jointly control resonant CEF--phonon hybridization through energetic alignment.

A second CEF--phonon coupling regime emerges in the 800--1000~cm$^{-1}$ region, characterized by a distinct signature from the near-resonant hybridization discussed above. Rather than the emergence of an additional branch, this response manifests as a pronounced field-induced redistribution of Raman spectral weight between the CEF$_3$ excitation and a nearby $E_g$ phonon. The latter corresponds to a P--O stretching mode near 867~cm$^{-1}$ (measured at 7 K), whose oxygen displacements modulate the local crystal-field of Co$^{2+}$. At ambient pressure, the two excitations are already nearly resonant, enabling substantial spectral-weight transfer under magnetic field \cite{hussain2025experimental}. Increasing pressure progressively detunes the excitations and suppresses their hybridization, as illustrated by the representative spectra at 0 and 16.8~GPa in Fig.~4(a). The complete pressure-dependent spectral evolution is presented in Supplementary Fig.~S7(a--d).

\begin{figure}[!htbp]
       \centering
       \includegraphics[width=.48\textwidth]{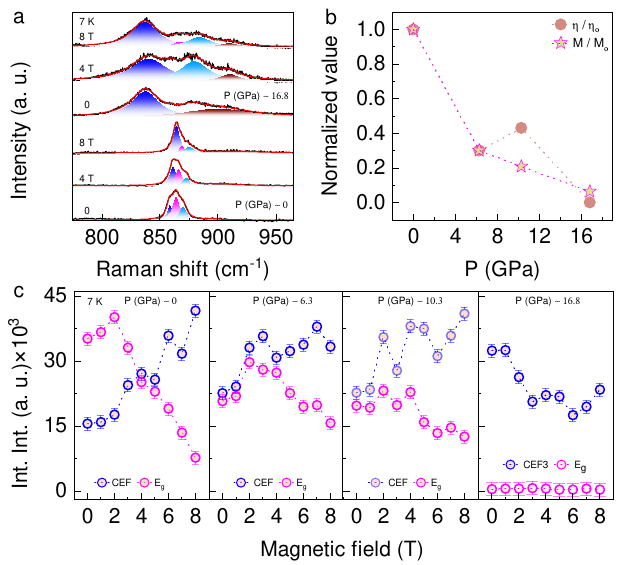}
       \caption{Pressure- and magnetic-field-dependent CEF$_3$--phonon hybridization in the high-frequency Raman region. (a) Representative Raman spectra at ambient pressure and 16.8~GPa. (b) Pressure dependence of the normalized spectral-weight transfer, $\eta/\eta_0$, and model-derived hybridization parameter, $M/M_0$. (c) Magnetic-field dependence of the integrated Raman intensities of the CEF$_3$ and $E_g$ phonon components at selected pressures, illustrating their field-induced spectral-weight redistribution.}
\end{figure} 

To quantify the pressure evolution of CEF$_3$--phonon hybridization, we introduce two complementary descriptors: the field-induced spectral-weight transfer, $\eta(P)$, and the model-derived hybridization parameter, $M(P)$. The former is experimentally extracted from the normalized CEF spectral-weight fraction,
\[
f_{\mathrm{CEF}_3}(P,B)=
\frac{A_{\mathrm{CEF}_3}(P,B)}
{A_{\mathrm{CEF}_3}(P,B)+A_{E_g}(P,B)},
\]
where $A_{\mathrm{CEF}_3}$ and $A_{E_g}$ denote the integrated intensities of the corresponding fitted Raman components. We define $\eta(P)=f_{\mathrm{CEF}_3}(P,8~\mathrm{T})-f_{\mathrm{CEF}_3}(P,0~\mathrm{T})$, which quantifies the magnitude and direction of the field-induced spectral-weight redistribution. The latter is defined within a minimal two-level model as $M(P)=4\lambda^2/[\Delta(P)^2+4\lambda^2]$, where $\lambda\simeq1.5~\mathrm{cm}^{-1}$ is the effective coupling strength and $\Delta(P)$ is the bare-mode detuning. Thus, $M(P)$ approaches unity at resonance and decreases as the detuning dominates over the coupling \cite{ye2021crystal,moseley2018spin}. Detailed definitions and extraction procedures are provided in Supplemental Sec.~S5.

To track the pressure evolution, both $\eta(P)$ and $M(P)$ are normalized to their respective ambient-pressure values [Fig.~4(b)]. Both exhibit an overall suppression with increasing pressure, consistent with progressively weakened CEF--phonon hybridization. While $M(P)$ decreases monotonically as the CEF--phonon detuning increases, $\eta(P)$ exhibits a modest non-monotonic enhancement near 10.3~GPa. This deviation may reflect additional contributions from pressure-dependent Raman matrix elements and uncertainties in the spectral-weight extraction. Nevertheless, the overall agreement between the two descriptors supports a predominantly detuning-driven suppression of CEF--phonon mixing. The corresponding field evolution of the integrated CEF$_3$ and $E_g$ Raman intensities is presented in Fig.~4(c). At ambient pressure, the CEF$_3$ intensity increases with magnetic field while the $E_g$ intensity decreases, evidencing pronounced spectral-weight transfer between the two modes. This anti-correlated response persists at 6.3 and 10.3~GPa but progressively weakens, becoming largely suppressed at 16.8~GPa, where the $E_g$ feature remains weak throughout the measured field range. 

In summary, we demonstrate that pressure tunes magnetic-phonon responses in $\mathrm{Na_2BaCo(PO_4)_2}$ by controlling the energetic alignment between CEF excitations and phonons. In the off-resonant regime, virtual CEF transitions modify the phonon self-energy, inducing magnetic-field-dependent splitting of an otherwise nonmagnetic phonon. As CEF$_1$ approaches resonance with a higher-frequency $E_g$ phonon, the response evolves into pronounced vibronic hybridization, with magnetic character redistributed among the coupled branches. A distinct higher-energy CEF$_3$--$E_g$ channel exhibits field-induced spectral-weight transfer, which is progressively suppressed as pressure increases the CEF--phonon detuning. Across the structural transition, the reconstruction of phonon eigenvectors modifies the orbit--lattice coupling, while the continued reduction in detuning sustains the enhancement of the magnetic phonon response despite the weaker coupling. Together, these results establish energetic alignment and orbit--lattice coupling as key determinants of CEF-mediated magnetic phonon responses, connecting off-resonant virtual dressing to resonant vibronic hybridization in a spin--orbit-entangled magnet.



\section*{Author Contributions}

G.H., J.Z., C.Z., and X.W. conceived and designed the experiments.
G.H., J.Z., X.W., and C.Z. performed the experiments and analyzed the data.
All authors discussed the results and reviewed the manuscript.

\section*{Author Notes}

\textsuperscript{\dag} These authors contributed equally to this work.
\nocite{*}
\bibliography{references}

\end{document}